\pdfoutput=1
\documentclass[conference,letterpaper]{IEEEtran}
\usepackage[T1]{fontenc}
\usepackage[utf8]{inputenc}
\usepackage{cite}
\usepackage[hyphens]{url}

\usepackage{amsmath}
\usepackage{booktabs}
\usepackage{graphicx}
\usepackage{xcolor}
\usepackage{xspace}
\usepackage{microtype}
\usepackage[hidelinks]{hyperref}
\usepackage[capitalize,noabbrev]{cleveref}

\newcommand{\sys}{\textsc{Mooring}\xspace}

\newcommand{\para}[1]{\smallskip\noindent\textbf{#1}}

\newcounter{takeaway}
\definecolor{takeframe}{HTML}{4A6390}
\definecolor{takefill}{HTML}{EEF1F6}
\definecolor{takehead}{HTML}{1F3251}
\newcommand{\takeaway}[1]{\par\smallskip\refstepcounter{takeaway}\noindent\fcolorbox{takeframe}{takefill}{\parbox{\dimexpr\columnwidth-2\fboxsep-2\fboxrule\relax}{\textcolor{takehead}{\textbf{Takeaway~\thetakeaway.}} #1}}\par\smallskip}

\makeatletter
\newcommand{\linebreakand}{%
  \end{@IEEEauthorhalign}
  \hfill\mbox{}\par
  \mbox{}\hfill\begin{@IEEEauthorhalign}
}
\makeatother

\begin{document}

\title{\sys: Scaling AI Agent Sandboxing with Memory Tiering and Pooling over CXL}

\author{
\IEEEauthorblockN{Igjae Kim}
\IEEEauthorblockA{KAIST\\
ijkim@casys.kaist.ac.kr}
\and
\IEEEauthorblockN{Kwanghoon Choi}
\IEEEauthorblockA{KAIST\\
khchoi@casys.kaist.ac.kr}
\and
\IEEEauthorblockN{Hongjin Kim}
\IEEEauthorblockA{KAIST\\
hjkim@casys.kaist.ac.kr}
\and
\IEEEauthorblockN{Minho Ha}
\IEEEauthorblockA{SK hynix Inc.\\
minho1.ha@sk.com}
\and
\IEEEauthorblockN{Jeongseob Ahn}
\IEEEauthorblockA{Korea University\\
jsahn@korea.ac.kr}
\linebreakand
\IEEEauthorblockN{Jaehyuk Huh}
\IEEEauthorblockA{KAIST\\
jhhuh@kaist.ac.kr}
}

\maketitle

\begin{abstract}
AI agents execute commands in sandboxes, typically microVMs, which wait for the LLM or a user for most of their
lifetime while holding all of their memory. Memory therefore limits how many sandboxes a node can host, and
short bursts of commands still exceed its cores. Snapshots and compression reclaim this memory, but the restore
before the next command often takes longer than the command itself. Adding CXL memory to each node avoids the
restore, but the idle pages of waiting sandboxes remain in DRAM, and one node can exhaust its memory or cores
while another has spare capacity. We present \sys, which builds on the insight that, while a sandbox waits, its
memory need not stay in DRAM and its next command need not run on the same node. Within a node, memory tiering
moves the pages of the longest-waiting sandboxes to CXL memory under memory pressure, where the next command
accesses them without a restore. Across nodes, memory pooling shares the CXL memory, which absorbs imbalance in
memory demand and enables lightweight migration: a waiting sandbox resumes on a node with idle cores and
accesses its pooled memory in place. In our evaluation on a two-node testbed with a shared CXL memory device, \sys hosted 3.6$\times$ as
many sandboxes as a baseline that reserves their memory in DRAM. Commands took 1.27$\times$ their DRAM-only
time, compared with 4.05$\times$ with snapshots, and pooling and migration reduced this slowdown from
1.44$\times$ to 1.28$\times$ under imbalanced load.
\end{abstract}
\section{Introduction}
\label{sec:intro}

AI agents are rapidly being adopted to automate tasks that previously required human intervention at each step.
Given a task such as fixing a bug, an agent uses a large language model (LLM) to select a command, executes it, and uses the result to select the next command. This cycle continues until the task is complete~\cite{react,sweagent}. Because the LLM selects the commands, the platform must treat them as untrusted code~\cite{prompt-injection}. The platform therefore runs each agent in a dedicated \emph{sandbox}, an isolated environment that preserves the agent's files and processes for the duration of the task. A sandbox is typically implemented as a lightweight virtual machine (microVM)~\cite{firecracker,e2b,vercel-sandbox}. Cloud providers now offer sandboxes
as a service~\cite{e2b,vercel-sandbox,agent-substrate}. As agent adoption grows, these platforms must increase the number of sandboxes they can host per node.

Scaling is difficult because a sandbox holds its memory through long idle periods. A sandbox is idle whenever
it is not executing a command, which accounts for most of its lifetime. During these periods, it waits for the
LLM to select the next command or for a user to send the next message. A waiting sandbox consumes no CPU, yet it
holds all of its memory, because the next command depends on the files and processes that earlier commands
produced. Consequently, waiting sandboxes occupy most of a node's memory while its cores remain lightly
utilized on average, and memory capacity limits the number of sandboxes that the node can
host~\cite{dsec}. CPU demand also exceeds the node's cores in short bursts, when the commands of many
sandboxes execute concurrently. Scaling thus faces two problems: the memory held by waiting sandboxes and the short bursts of CPU demand.

\begin{figure}[t]
  \centering
  \includegraphics[width=\columnwidth]{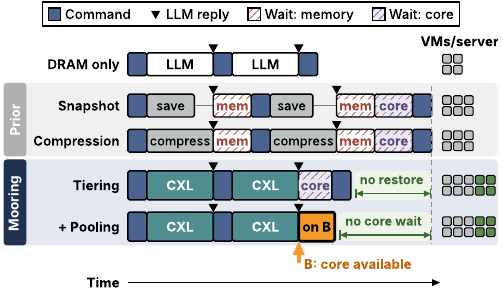}
  \caption{Overview of \sys.\sys hosts the most sandboxes and starts the next command without
    waiting for a restore or idle CPU core.}
  \label{fig:intro}
\end{figure}

To run more sandboxes, a platform must reclaim the memory of waiting sandboxes. Existing techniques save this memory to an SSD (snapshots) or compress it (compression) during a wait, and restore
it before the next command executes~\cite{e2b,agent-substrate}.
However, an agent's commands are short, so a restore often takes longer than the command that waits for it.
To avoid frequent restores, a system can save a sandbox only after it has waited for a fixed
time~\cite{serverless-wild}, but the sandboxes that resume sooner then release no memory. Thus, these techniques run more sandboxes only at the cost of slower commands (\cref{fig:intro}).
CXL memory can reclaim this memory without a restore. A node moves idle pages to CXL memory, which is slower
than DRAM but remains directly accessible to the next command. As long as the pages that a command accesses
reside in DRAM, the slowdown is small. However, adding CXL memory to each node as
additional capacity~\cite{pond,tpp} is insufficient, for two reasons.

First, waiting sandboxes can retain DRAM while active sandboxes need it. Each microVM has its own share of
DRAM, and guest-driven tiering moves pages to CXL memory in response to pressure within that guest.
Because a waiting sandbox makes no new allocations, its pages can remain in DRAM even when other
sandboxes are under pressure.

Second, resource demand can become imbalanced across nodes. The scheduler places each sandbox at creation,
before it knows the memory and CPU demands of the commands the agent will subsequently select. One node
can therefore exhaust its memory or CPU capacity while another has resources to spare, a pattern observed
in production clusters~\cite{pond,alibaba-imbalance}. Migrating a sandbox can relieve an overloaded node,
but conventional live migration copies the sandbox's memory to the destination, consuming time and
bandwidth in proportion to the amount of memory transferred~\cite{live-migration}.

We present \sys, which tiers and pools the memory of agent sandboxes (\cref{fig:intro}).
Its key insight is that, \emph{while a sandbox waits, its memory need not stay in DRAM and its next command need
not run on the same node}. Existing techniques exploit this only at the cost of a restore or a memory copy
before the next command. \sys instead keeps the memory of waiting sandboxes directly accessible in CXL memory
that all nodes share.

Within a node,
\emph{memory tiering} provides the sandboxes that execute commands with as much DRAM as possible, so that most of
their new allocations are served from DRAM. To this end, \sys reclaims DRAM from waiting sandboxes under memory
pressure. The sandbox that has waited longest releases
its DRAM first. The released pages move to CXL memory, where the next
command accesses them without a restore, and the pages that it accesses frequently are promoted back to DRAM.
When CXL memory is also exhausted, \sys saves the longest-waiting sandbox to the SSD.

\begin{figure}[t]
  \centering
  \includegraphics[width=\columnwidth]{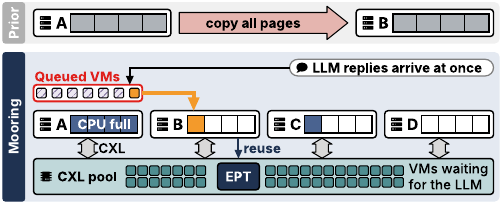}
  \caption{Prior work copies all pages of a migrating VM. \sys resumes a waiting sandbox on a node with idle
    cores.}
  \label{fig:intro-pool}
\end{figure}

Across nodes, \emph{memory pooling} shares the CXL memory among all nodes instead of dividing it among them.
The pages that sandboxes release move to this common pool, so a node with insufficient memory uses capacity
that another node leaves unused. The pool thereby absorbs the differences in memory demand that scheduling
cannot prevent. It also relieves bursts of CPU demand. A waiting sandbox whose memory resides in the pool is
accessible from every node, so it can execute its next command on a node with idle cores. Only its CPU state
crosses the network, and the destination accesses the pooled memory in place.
\sys migrates a sandbox
only during a wait, so a migration never disrupts the execution of a command. We refer to this as a
\emph{lightweight migration} (\cref{fig:intro-pool}).

We implemented \sys and validated it on real pooled CXL memory, with two nodes that share one CXL memory
device. Although the device provides no cache coherence across nodes, \sys migrates sandboxes correctly.
On recorded agent workloads, \sys hosted 3.6$\times$ as many sandboxes as a baseline that reserves the memory of
every sandbox in DRAM. Commands incurred a slowdown of 1.27$\times$, compared with 4.05$\times$ with snapshots.

In summary, this paper makes the following contributions:
\begin{itemize}\setlength{\itemsep}{1pt}\setlength{\parskip}{0pt}
  \item \textbf{Characterization of waits.} We show that agent sandboxes wait for most of their lifetime while
    holding their memory, seconds for the LLM and minutes for a user.
  \item \textbf{Memory tiering for waiting sandboxes.} We design memory tiering that reclaims DRAM from waiting sandboxes, so that the
    sandboxes that execute commands allocate most of their new pages in DRAM.
  \item \textbf{Memory pooling for load balancing} We share one CXL memory pool among nodes. The pool
    absorbs imbalance in memory demand and relieves imbalance in CPU demand by enabling lightweight migration of
    waiting sandboxes to nodes with idle cores.
\end{itemize}
\section{Background}
\label{sec:background}

\subsection{AI Agents}
\label{sec:bg-agent}

An AI agent consists of a large language model (LLM) and a \emph{harness}, the program that drives the LLM. 
The
LLM chooses each action as a tool call, and the harness executes the call and returns its result to the LLM.
Coding agents, such as Claude Code and Codex, target software engineering tasks, and they typically rely on a
shell tool whose commands install packages, edit and build code, and run tests~\cite{react,sweagent} Since the LLM
can behave in ways the user did not intend, the harness treats these commands as untrusted code and runs them in a
\emph{sandbox}, an isolated environment that holds one session's files, processes, and memory~\cite{sweagent,e2b}.

The harness runs the agent in a loop of \emph{steps}. In each \emph{step}, it sends the history so far to the LLM,
executes the tool calls in the LLM's reply inside the sandbox, and appends their results to the history. A
\emph{turn} is the steps that answer one user message, and it ends when the LLM replies without a tool call. For
instance, to fix a bug, the LLM may read a file, edit it, and run the tests in three steps, and its next reply,
which reports the fix, ends the turn. A \emph{session} is all turns of one task. Its sandbox stays alive for the
whole session, since each step builds on the files and processes that earlier steps left behind. Within a session,
a \emph{command} is the interval from issuing a tool call to receiving its result, and a \emph{wait} is the
interval from then until the next command. A wait between steps is an \emph{LLM wait} and takes seconds, and a
wait between turns is a \emph{user wait} and takes minutes to hours~\cite{agentic-wild}.

\subsection{Agent Sandboxes}
\label{sec:bg-sandbox}

Text that an agent reads, such as a web page or an issue, can steer its LLM into running an attacker's
commands~\cite{prompt-injection}. An agent platform therefore isolates each sandbox from its server and from other sandboxes in one of three ways. A \emph{container} isolates a group of
processes within the server's kernel. It starts quickly and incurs little memory overhead, but it shares the kernel and its large system-call interface
with every other container, so a single bug in the kernel or the container runtime can let an attacker escape to
the server~\cite{container-security,runc-cve}. A \emph{virtual machine} (VM) runs its own kernel on virtual hardware and is thus more strongly isolated, but a
conventional VM emulates a whole machine, so it starts slowly and adds memory overhead to every sandbox. A \emph{microVM} keeps the isolation of a VM but emulates only a few devices, so its startup time and memory
overhead approach those of a container~\cite{firecracker}. A VM's state is also self-contained, so a
server can snapshot a sandbox with its running processes~\cite{reap} or move it to another
server~\cite{live-migration}. Several agent platforms run their sandboxes in
microVMs~\cite{firecracker-blog,e2b,vercel-sandbox}. Our prototype runs each sandbox in a
Firecracker microVM.

We call the server the \emph{host} and a VM its \emph{guest}. A hypervisor in the host kernel runs the guest's
virtual CPUs (vCPUs), and the guest kernel manages the guest's memory, which the host sees only as
\emph{guest-physical} pages. A platform runs one sandbox for every active session. The more sandboxes each server
hosts, the fewer servers the platform needs, so operators aim to consolidate sandboxes aggressively~\cite {dsec}.

\subsection{Overcommitting Sandbox Memory}
\label{sec:bg-memsave}

Memory capacity is the key limiting factor in sandbox consolidation. Most sandboxes sit idle, but keep all
of their memory. In DSec, about 90\% of sampled sandboxes averaged at most 5\% of their requested CPU~\cite{dsec}.
Thus, a server can host more sandboxes than its DRAM holds only by \emph{overcommitting} memory, reclaiming
the memory of waiting sandboxes and bringing it back before their next command. Several sandbox platforms
reclaim this memory with snapshots~\cite{e2b, agent-substrate}. A snapshot pauses the VM, saves its memory
and device state to storage, and returns its DRAM to the host. 
The next request waits for the restore~\cite{dsec}. A restore 
reads all of the memory before the VM runs or maps the snapshot and loads each page when the guest first touches
it, which we call a lazy restore. Serverless systems shorten a lazy restore by recording the pages a run
touched and prefetching them~\cite{reap,faasnap}.
To avoid
restores, serverless platforms keep an idle instance in memory until a keep-alive timeout expires and release
it only then~\cite{serverless-wild}.

Compression keeps the memory in DRAM in compressed form and decompresses a page before the guest uses it.
Far-memory systems in datacenters offload cold pages to compressed memory, an SSD, or another server and fetch
them back on access~\cite{far-memory,tmo,infiniswap}. For serverless containers, FaaSMem offloads the pages of
idle instances to a memory pool~\cite{faasmem}. Like a restore, these methods bring the memory back before or
during the next access. Other methods reduce how much memory sandboxes hold. A balloon driver or the guest's free-page report returns pages the guest does not
use~\cite{esx-memory,dsec}, and the host merges identical pages or starts sandboxes from shared
templates~\cite{ksm,medes,trenv}.

\subsection{CXL Pooled Memory}
\label{sec:bg-cxl}

The DRAM capacity of a server is bounded by its memory channels and DIMM slots, and DRAM already accounts for 
a large share of server cost~\cite{pond,tpp}. CXL offers another way to add memory over PCI Express lanes, and
the processor accesses that memory with ordinary load and store instructions~\cite{cxl-spec}. CXL memory is
slower than local DRAM, with latency close to that of memory on a remote socket~\cite{demystifying-cxl,cxl-at-scale}. 
Linux exposes it as a NUMA node without CPUs, and tiering kernels treat this node as a slower tier below DRAM.
They \emph{promote} frequently accessed CXL pages to DRAM and \emph{demote} cold DRAM pages to CXL, mainly when
DRAM falls below a watermark~\cite{tpp,memtis}.
In sandboxes, a guest kernel can tier its memory in the same way. The host exposes CXL memory to the guest as a CPU-less node, which the heterogeneous memory attribute table (HMAT) marks as slower~\cite{pond,tpp}.

A single CXL device can also serve several servers. \emph{Pooling} assigns regions of the device
to servers, and a device with dynamic capacity reassigns them at run time, so capacity can follow demand from
one server to another~\cite{cxl-spec,pond}. \emph{Sharing} goes further and enables several servers to map the same
bytes, so data one server writes can be read by another without a copy. To keep shared bytes coherent,
a CXL device can invalidate the copies of a line cached on other servers when one server writes it, or it can leave
coherence to software~\cite{cxl-spec}. Our device leaves it to software, so a server can read a stale cached copy
after another server writes the same address.
Handing data from one server to another therefore takes two steps. The old owner stops every writer, including a guest and its virtual devices, and writes back its changes. The new owner then invalidates its stale cache lines before it reads~\cite{cxlalloc}.

\section{Opportunities and Challenges}
\label{sec:motivation}

This section shows that agent sandboxes offer a significant opportunity for memory overcommitment
and identifies two challenges in exploiting it. Sandboxes spend most of their time waiting for the
LLM or the user,  and each command touches little of their memory, so most of it could live in CXL.
First, existing snapshot and tiering techniques
cannot reclaim this memory within waits that often last only seconds.
Second, servers become imbalanced after placement, with one short of memory or cores while another
has them to spare. All measurements run on our prototype,
which consists of two servers that share a real CXL memory pool.

\subsection{Agent Workload Characterization}
\label{sec:mot-traces}
\label{sec:mot-waits}

To understand how agent sandboxes behave, we replay recorded agent trajectories in three settings. For autonomous coding, we use 215 mini-SWE-agent runs on SWE-bench Multilingual~\cite{sweagent,swebench} and 178 Terminus-2 runs on Terminal-Bench~\cite{terminalbench}. For interactive coding, where a person steers the agent, we split each trajectory into turns and insert user waits between them, both derived from a public trace of 301K GitHub Copilot agent sessions~\cite{agentic-wild,azure-ghcp}. RL rollout launches sessions in groups. Synchronous RL algorithms such as GRPO start the rollouts of a task together~\cite{grpo}, so we start eight trajectories of the same task at once. In every setting, each session replays its recorded commands in a microVM built from the task's original image and waits for the recorded LLM time between steps.

\begin{figure}[t]
  \centering
  \includegraphics[width=\columnwidth]{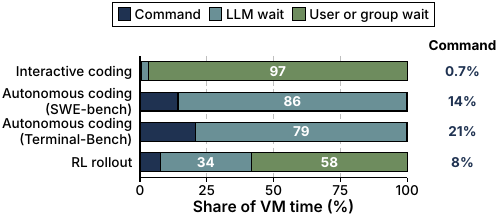}
  \caption{Sandboxes spend most of their time waiting.}
  \label{fig:m1a}
\end{figure}

\begin{figure}[t]
  \centering
  \includegraphics[width=\columnwidth]{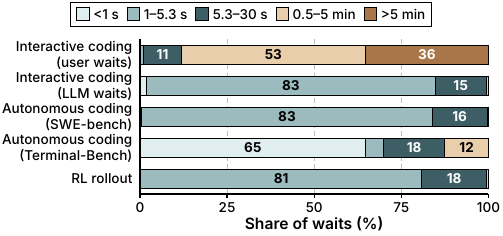}
  \caption{LLM waits last seconds and user waits minutes.}
  \label{fig:m1b}
\end{figure}

\begin{figure}[t]
  \centering
  \includegraphics[width=\columnwidth]{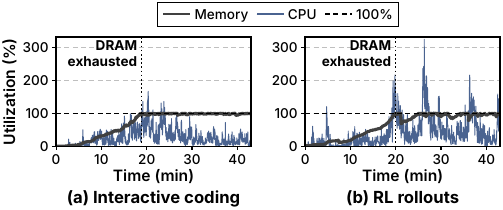}
  \caption{Memory and CPU utilization while new sessions are admitted.}
  \label{fig:m1c}
\end{figure}

\para{Idle time dominates.} \autoref{fig:m1a} shows that sandboxes spend most of their lives waiting for the LLM or
the user, while tool execution takes only 0.7--21\% of sandbox time. A sandbox spends 97\% of its time waiting
for the person in interactive coding and 58\% waiting for the rest of its group in RL rollouts. 

A sandbox becomes idle mainly for two reasons. It waits either for a reply from the LLM or for the next input from the user. \autoref{fig:m1b} presents the share of waits by length for each case. The two kinds of waits differ in length by one to two orders of magnitude. In interactive coding, where both occur, 83\% of LLM waits last 1--5.3\,s, whereas about half of user waits last 0.5--5\,min and 36\% exceed 5\,min. Across the remaining three workloads, LLM waits are consistently short. In SWE-bench and RL rollouts, 81--83\% of them last 1--5.3\,s, and in Terminal-Bench, 65\% end within 1\,s.

\para{Memory limits consolidation.} Since idle sandboxes still hold their memory, a server runs out of memory long before it runs out of CPU. \autoref{fig:m1c} shows memory and CPU utilization as we admitted new sessions to one server until its sandboxes used up the 116\,GiB of DRAM available to them. Interactive coding reached this limit after 18.8 minutes, with 206 live sandboxes of about 0.56\,GiB each, and RL rollouts reached it after 19.9 minutes with 192 sandboxes. At that point, CPU was far from saturated. Interactive coding kept only 31\% of the 32 cores busy on average, and RL rollouts 57\%. This matches DSec's report for its production sandboxes~\cite{dsec}.

\para{Bursty CPU demand.} Although average CPU use stayed low, demand briefly exceeded the cores. Counting vCPUs that waited for a core, CPU utilization passed 100\% in 3\% of the seconds for interactive coding and in 16\% for RL rollouts. These bursts lasted a median of 2\,s and peaked at 1.7$\times$ and 3.2$\times$ the cores, respectively. In the RL bursts, builds and tests from about 15 groups overlapped, and heavy commands such as Maven, cargo, and Go builds accounted for 72\% of the CPU time that commands used. The CPU left idle at the memory limit is therefore not free to spend at any moment.

\takeaway{Sandboxes hold their memory through waits whose length is hard to predict when they begin, so a server exhausts its DRAM
well before its cores, yet bursts of commands still exceed the cores briefly.}

\subsection{Reclaiming Idle Memory}
\label{sec:mot-snapshot}
\label{sec:mot-tiering}

\begin{figure}[t]
  \centering
  \includegraphics[width=\columnwidth]{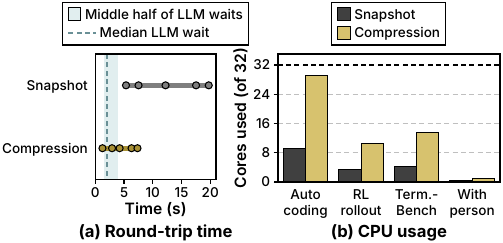}
  \caption{Cost of snapshots and compression. (a) Time to reclaim and restore one sandbox. (b) CPU usage for 100 sandboxes.}
  \label{fig:m2}
\end{figure}

We analyze the cost of reclaiming the memory of idle sandboxes, first with snapshots and compression
(\autoref{sec:bg-memsave}), and then with CXL memory tiering (\autoref{sec:bg-cxl}).

\para{Snapshots and compression.} Both process all the memory of a sandbox, even the memory that the next command does not use, so their cost depends on the size of the sandbox. Snapshots pay this cost on the SSD. Even for the smallest autonomous coding sandbox we replayed, taking a snapshot and fully restoring it took 0.74\,s, more than a third of the median LLM wait. \autoref{fig:m2}\textcolor{green!80!black}{a} shows that when five such sandboxes share one SSD, their snapshots compete for its bandwidth, and every round trip took 5.3\,s or more, longer than nearly all LLM waits. At the rate of LLM waits, a server with 100 sandboxes would start 24 snapshots and as many restores every second, more than one SSD can serve. \autoref{fig:m2}\textcolor{green!80!black}{b} shows that these snapshots would also occupy at least 9 of the 32 cores of the server in autonomous coding.

Compression avoids the SSD but pays the cost in CPU time. In \autoref{fig:m2}\textcolor{green!80!black}{a}, compressing and decompressing a whole sandbox took nearly as long as the median LLM wait, and in \autoref{fig:m2}\textcolor{green!80!black}{b}, compression at the rate of LLM waits would occupy 29 of the 32 cores in autonomous coding. Both methods thus take cores away from the commands of the other sandboxes.

\begin{figure}[t]
  \centering
  \includegraphics[width=\columnwidth]{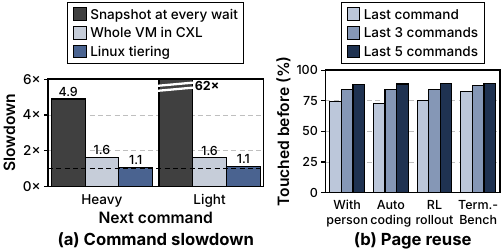}
  \caption{Slowdown and page reuse of the next command. (a) Time of the next command relative to DRAM only.
    (b) Share of a command's pages that earlier commands touched.}
  \label{fig:m3a}
\end{figure}

Snapshots and compression also slow the next command of a sandbox, which waits for its memory before it starts.
\autoref{fig:m3a}\textcolor{green!80!black}{a} compares each command
with the same command run while all memory stays in DRAM, for five autonomous coding sandboxes that share one
SSD and take a snapshot in each wait.
Heavy commands such as tests and builds, which run for about a second, took 4.9$\times$ their
DRAM-only time, and light commands, which run for milliseconds, took 62$\times$. The delay is set by the sandbox's size and the SSD's load and is independent of the command, so short commands
are slowed the most.
A keep-alive timeout avoids most restores but frees nothing during short waits. Snapshots and compression thus suit only waits far longer than a restore.

\para{Memory tiering with CXL.} CXL capacity is not bound by a server's DIMM slots and memory channels, so
a server can add it to hold the memory that waiting sandboxes do not use. The next command reads this
memory in place, so, unlike a snapshot, it needs no restore. It is slower than DRAM, however, so
the cost depends on which pages reside in CXL. \autoref{fig:m3a}\textcolor{green!80!black}{a} shows that
with a whole sandbox in CXL, commands took about 1.6$\times$ their DRAM-only time. With Linux tiering in
the guest and half of the memory of each sandbox in DRAM, they took about 1.1$\times$, less than after
either restore, and the sandboxes together held 5.5\,GiB of DRAM instead of 11.4\,GiB. The pages that
a command needs in DRAM are few. A command touched only 0.8--2.8\% of the memory of its VM, and
\autoref{fig:m3a}\textcolor{green!80!black}{b} shows that the previous command had already touched
about three quarters of those pages.

Most of the DRAM of a waiting sandbox is thus not needed by its next command, but existing tiering does not free it.
With DRAM only, the sandboxes had not accessed 47--93\% of their resident memory in the last 60\,s. Linux tiering
in the guest keeps the hot pages of a sandbox in its DRAM node, but it works within one sandbox and demotes only when
that node is under memory pressure. In the run with half of the memory of each sandbox in DRAM, the sandboxes
retained 96\% of their DRAM nodes even while they waited.
A host could instead find the cold pages itself, but it sees a VM as one range of guest-physical memory and reads the guest’s accesses from the extended page table (EPT) one page at a time. One scan of a VM costs about 50 ms of CPU time per GiB of its memory.

\takeaway{Snapshots and compression are too costly at every wait, whereas CXL memory needs no restore, and
because a command mostly reuses the pages of the previous one, tiering keeps the slowdown small.}

\subsection{Resource Imbalance}
\label{sec:mot-imbalance}

\begin{figure}[t]
  \centering
  \includegraphics[width=\columnwidth]{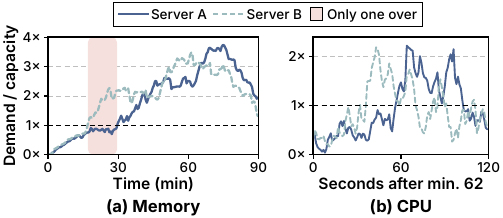}
  \caption{Demand on two servers with DRAM only (a) DRAM held
    by VMs and requested by waiting sessions. (b) Sum of busy cores and waiting vCPUs}
  \label{fig:m4}
\end{figure}

\begin{figure}[t]
  \centering
  \includegraphics[width=\columnwidth]{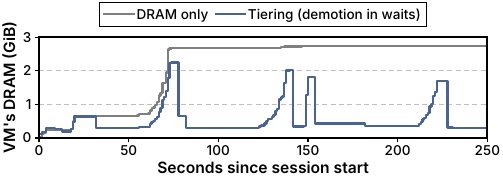}
  \caption{DRAM held by one VM from the start of its session, with DRAM only and with demotion in waits.}
  \label{fig:m4c}
\end{figure}

Among the servers that host sandboxes, one exhausts its DRAM or its cores while another has them unused.
\autoref{fig:m4} shows this imbalance for one stream of autonomous coding sessions that we replayed on
two servers, sending each arriving session to the server with more free DRAM. In 
\autoref{fig:m4}\textcolor{green!80!black}{a}, one server exceeded its DRAM while the other had DRAM
unused in 42\% of the first 30 minutes. In \autoref{fig:m4}\textcolor{green!80!black}{b}, heavy commands
running together on one server exceeded its cores for a median of two seconds, while the other server
had cores to spare. Prior studies have observed the same imbalance in production clusters~\cite{pond,
alibaba-imbalance,sandpiper}.
A sandbox is placed when it arrives, and its demand appears later, set by what the agent installs and builds.
The sessions of this stream peaked anywhere from 0.1 to 4.7\,GiB of memory, so the memory use of the servers diverged
after placement. The demand of a sandbox cannot be predicted when it is placed, so placement cannot prevent this
imbalance. Tiering makes the demand even harder to predict. \autoref{fig:m4c} shows the DRAM held by one sandbox
over its session. With DRAM only, it grows once and stays. With demotion in waits, it rises at each heavy command
and falls again in the wait. When tiering enables a server to consolidate more sandboxes, the server thus
exhausts its DRAM in bursts even when its average usage fits.

Since placement cannot prevent this imbalance, a server has to correct it after it appears by migrating a
sandbox to another server with unused capacity. However, existing mechanisms make each migration costly.
Live migration copies the memory of the sandbox VM to the destination while the VM keeps running, and
pauses it only briefly to send the pages written during the copy~\cite{live-migration}. The copy takes
time and network bandwidth in proportion to the memory of the VM, and it adds load to a server that is already
overloaded. Since a CPU burst lasts about two seconds, a migration helps only if it completes well within
that time. The destination also needs as much free DRAM as the VM holds, so the migration shifts the memory
demand to another server without reducing it. 

FM$^2$, a recent CXL-based migration system~\cite{fm2}, avoids the network transfer with a shadow copy in a
CXL pool, but it still copies the memory into the DRAM of the destination and keeps both copies. Relieving the imbalance therefore requires
capacity that any server can draw on and a migration that does
not copy the memory of the VM. A shared CXL pool could
provide both. A server could use the capacity that another
leaves idle, and a waiting sandbox whose pages reside in the
pool could run its next command on another server without a
copy.

\takeaway{A VM's demand is unknown at placement, so servers become imbalanced in memory and CPU, and
existing mechanisms, which copy a VM's memory, make each move costly.}

\section{Design}
\label{sec:design}

\label{sec:design-overview}

\sys scales agent sandboxes across servers that share a CXL memory pool. Its key insight is that a waiting sandbox is tied to neither its DRAM nor its server. \sys builds on this insight with two techniques. First, \emph{memory tiering} takes DRAM from waiting sandboxes whenever their server needs it, starting with those that have waited longest. Their pages move to CXL, where the next command reads them in place without a restore. Second, \emph{pool-based load balancing} migrates a waiting sandbox from a server that runs short of cores to one with idle cores. Since the demoted pages and the EPT of the sandbox already reside in the pool, only its execution state crosses the network. Each sandbox runs in a microVM with its own guest kernel.

\subsection{Memory Tiering for Agent Sandboxes}
\label{sec:design-tier}

\begin{figure}[t]
  \centering
  \includegraphics[width=\columnwidth]{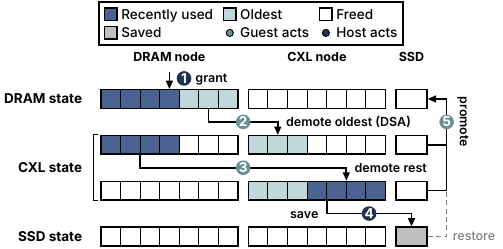}
  \caption{Memory tiering for one sandbox VM across the DRAM, CXL, and SSD layers.}
  \label{fig:tiering}
\end{figure}

When a server experiences memory pressure, \sys reclaims DRAM from its waiting sandboxes through memory
tiering. \autoref{fig:tiering} shows the three states of a sandbox, which differ in where its memory resides. 
In the \emph{DRAM} state, all of its memory is in DRAM. In the \emph{CXL} state, only the pages that its recent
commands accessed remain in DRAM, and the rest reside in CXL. In the \emph{SSD} state, a snapshot on the SSD
holds all of its memory. While a sandbox runs, \sys grants it more DRAM as its commands need it (step 1).
\sys ranks the waiting sandboxes by how long they have already waited and takes more memory from a sandbox
the longer it has waited. As observed in \autoref{sec:mot-traces}, LLM waits usually last only a few seconds,
so a wait that lasts longer is likely a user wait, which can last minutes. From the selected sandbox,
\sys demotes its oldest pages first from DRAM to CXL (step 2). If the sandbox keeps waiting, \sys eventually
demotes all of its pages that can move (step 3). When the usage of the pool is also high, \sys takes a snapshot
of the sandbox that has waited longest, which moves it to the SSD state (step 4).
Whenever its next command arrives, a sandbox in the CXL state starts it immediately and reads its CXL pages
in place, and the pages that the command touches return to DRAM (step 5). Only a sandbox in the SSD state
incurs a restore before its next command.

\label{sec:design-grant}
\para{Guest--host coordination.}
A command runs slower when the pages it accesses reside in CXL. Tiering has to decide which pages of a
sandbox remain in DRAM and how much DRAM the sandbox holds, and neither the host nor the guest can decide
both alone. The host sees a sandbox as one range of guest-physical memory and cannot distinguish the pages
in use from free ones, so it needs to scan the accessed bits of the whole EPT of the sandbox to find the
pages that commands accessed, at about 50\,ms of CPU time per GiB. An accessed bit also reports only whether
a page was touched since the last scan, so ranking the pages by age would require the host to repeat this scan
throughout every command. The guest kernel scans only the pages in use and reads their accessed bits from
its own page tables, and its LRU lists already track the age of every page of the sandbox by age, process
memory and page cache alike, as part of its ordinary memory management. However, the guest decides within
one sandbox and cannot know how much DRAM the other sandboxes require. \sys delegates the choice of 
pages to the guest and keeps the choice of amount in the host.

For the pages, each sandbox sees its memory as two NUMA nodes, a DRAM node that holds its vCPUs and a
CPU-less CXL node that the hypervisor marks as slower. The guest kernel thus allocates new pages on the
DRAM node first and can move pages between the two nodes. For the amount, \sys uses a balloon
driver~\cite{esx-memory} running in the guest. At the request of the host, the driver allocates guest pages
that it never uses, so the host can reclaim the memory behind them. Inflating the balloon thus takes memory
from the guest, and deflating it returns memory. In \sys, the balloon holds the part of the DRAM node that
has no DRAM behind it, so the host sets how much DRAM a sandbox holds by resizing the balloon. 
The guest reports the free memory of its DRAM and CXL nodes to a host daemon, which keeps
one DRAM budget for the server. When the DRAM node of a running sandbox is nearly full, the daemon
deflates its balloon in 64\,MiB chunks (step 1). If the budget is exhausted, the daemon denies
the grant and the new pages are placed on the CXL node, so the command does not wait for DRAM.

\para{Demotion.}
\sys never takes DRAM from a running sandbox. Demotion would consume a core that the command needs
and move pages that the command may be using, so \sys defers the work to the next wait.
In a wait, the guest moves the chosen pages (steps~2 and~3)
through its own page migration, but instead of copying each page itself it collects the copies of many pages
into one batch and passes the batch to the host. The host executes each batch on the Intel Data Streaming
Accelerator (DSA)~\cite{dsa}, a copy engine on the CPU package, so the copies consume no core. The guest then inflates the balloon over the freed pages, and the daemon releases the DRAM behind
them. In both demotion and promotion, the data thus moves inside the guest, from a guest-physical page of one node to a
guest-physical page of the other. The host never relocates the memory behind the CXL node, so the EPT for this node
does not change, and another server can later reuse it (\autoref{sec:design-pool}).

\subsection{Pool-Based Load Balancing}

Servers exhaust their DRAM or cores at different times, and placement cannot prevent this, so a server that
lacks a resource should use the spare capacity of another. For memory, all servers draw CXL memory from
one pool. Each server initially receives an equal share, and \sys periodically reassigns unused capacity to
the server that runs short. However, cores cannot be shared in this manner, because a sandbox runs only on
the cores of the server that hosts it. Therefore, \sys migrates a waiting sandbox to a server with idle cores,
where its next command runs. The migration is useful only if it completes in a small fraction of the burst
that it avoids, which lasts a median of 2\,s, so it cannot copy all of the memory of the sandbox.

The pages that a waiting sandbox has demoted already reside in the pool, and \sys stores its EPT there as well,
so a migration neither copies these pages nor rebuilds their EPT entries. Only the pages
that remain in DRAM are copied and mapped again, and \sys migrates only sandboxes that hold few of them.
EPT entries contain host-physical addresses, so all servers map the CXL device at the same
physical address. Each sandbox is assigned fixed locations in the pool for these pages and for its
EPT, so an EPT entry that one server writes remains valid on another.

\para{Coherence.}
Since the CXL device does not keep the caches of the servers coherent, a server could read a stale
copy of a line that another server has written. \sys runs each sandbox on at most one server at a time.
Before a sandbox runs on another server, the server that ran it writes back to CXL every cache line that the sandbox or its
devices modified, and the other server invalidates its cached copies of those lines. Applying this to all of the
memory of the sandbox would take time in proportion to its size, as a copy does, so \sys identifies the modified pages
from two write logs that exist for live migration~\cite{live-migration}. The hypervisor's dirty log records the
pages that the vCPUs write, and Firecracker records the pages that its emulated devices write. The EPT also
resides in the pool, and the processor sets accessed and dirty bits in its entries without any log, so the servers
write back and invalidate the whole EPT region of the sandbox each time, which is far smaller than its memory.

\label{sec:design-pool}

\begin{figure}[t]
  \centering
  \includegraphics[width=\columnwidth]{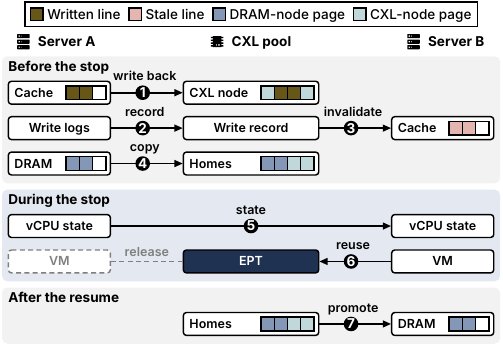}
  \caption{VM migration from server A to server B.}
  \label{fig:switch}
\end{figure}

\para{Migration.}
\autoref{fig:switch} shows a migration from server {\tt A} to server {\tt B} in three phases.
To keep the stop short, {\tt A} does most of the work before it stops the sandbox. {\tt A} writes back the pages
that the sandbox has written (step 1) and publishes their list in the write record of the sandbox in
the pool (step 2), and {\tt B} invalidates its cached copies of them (step 3). 
The pages of the CXL node and the EPT stay in place, so {\tt B} can later reuse the EPT entries for these pages
without an EPT fault. The pages of the DRAM node reside in the DRAM of {\tt A}, which {\tt B} cannot access, so {\tt A} copies
them to their locations in the pool with DSA (step~4). During the stop, {\tt A} writes back or copies only the
pages written in the meantime and sends the execution state of the sandbox, the registers of its vCPUs and
the state of its devices, to {\tt B} (step~5). This state, about 14\,KB, is all that crosses the network. {\tt B}
invalidates its cached copies of the pages written last, attaches the sandbox to the EPT in the pool
(step~6), and resumes it. After the resume, the next command starts on {\tt B} immediately and reads the DRAM-node
pages from the pool, and {\tt B} promotes them into its own DRAM in the background with DSA while its DRAM usage
stays below a promotion level (step~7). The EPT entries for these pages pointed to the DRAM of {\tt A}, so {\tt A}
removes them and {\tt B} builds them again. The cost of a migration therefore grows with the pages that the
sandbox holds in DRAM and not with its total memory.

\label{sec:design-when}
\sys migrates a sandbox only when the benefit outweighs the cost. It judges both from the current state of the two
servers and does not predict what the sandbox will do next. A migration should not interrupt a command, so \sys
considers a sandbox only when its next command arrives. A server has a fixed number of physical cores, which the
vCPUs of all its sandboxes share. The migration helps only if the arriving command would otherwise wait for one of
them, so the server of the sandbox has to be overloaded. Its CPU demand, the physical cores in use plus the vCPUs that wait
for one, has to have exceeded the number of its physical cores over the recent past. The destination then has to be
able to run the command faster. It needs idle physical cores, both over the same period and at present. It also needs room in DRAM for the pages that the sandbox held in DRAM, because the sandbox runs slower
until these pages are promoted (step~7). Finally, the migration itself
has to be cheap. Its cost grows with the pages that the sandbox holds in DRAM, so \sys migrates only sandboxes that hold little DRAM.
A sandbox that has just migrated also stays where it is for a while, so that sandboxes do not move back and forth.
This lightweight
migration is useful beyond CPU bursts. When a platform scales out by adding a server, \sys can migrate waiting sandboxes
to it, and an operator can drain a server before maintenance or an upgrade.

\section{Implementation}
\label{sec:impl}

\para{Tiering}
The guest runs Linux~6.12 with patches for the demotion request, the copy requests to the host, and the balloon.
Firecracker does not expose NUMA nodes to a guest, so we added ACPI tables that present the DRAM and CXL nodes,
with an HMAT that marks the CXL node as slower. At each demotion request, the guest first demotes every DRAM page
that it has not accessed since the previous request, even beyond the requested amount, because a command mostly
reuses the pages of the previous one (\autoref{fig:m3a}\textcolor{green!80!black}{b}). A host daemon serves the
copy requests of all VMs from one DSA work queue and falls back to a CPU copy.

\para{Pool and migration}
Each server maps the CXL device as one device-DAX range at the same physical address, which required identical
memory layouts and microcode. A kernel module assigns every VM fixed locations in this range and
performs the write-back and invalidation. KVM patches allocate a VM's EPT pages from the pool and add calls that
release the EPT on one server and reuse it on another. Firecracker backs guest memory with the pool, records the
writes of its emulated devices, and saves and restores the vCPU and device state. The destination starts its
Firecracker process before the stop. Both servers run Linux~6.6 with patches for CXL dynamic capacity and hold
the same read-only root image.

We designed every mechanism and policy of \sys ourselves. LLM coding agents wrote parts of the code under our
direction and helped optimize it. We validated the implementation ourselves on the two servers.

\section{Evaluation}
\label{sec:eval}

We compare \sys with reservation and snapshot on three traces (\autoref{sec:eval-main}) and examine a
server that stays overloaded (\autoref{sec:eval-imbalance}). We then build its tiering in two steps
(\autoref{sec:eval-tiering}), measure the commands that follow a migration (\autoref{sec:eval-migration}), and add a
server to an overloaded one (\autoref{sec:eval-fleet}).
\subsection{Methodology}
\label{sec:eval-method}

\begin{table}[t]
  \centering
  \footnotesize
  \setlength{\tabcolsep}{3pt}\begin{tabular}{@{}p{1.6cm}p{2.6cm}p{3.4cm}@{}}
    \toprule
    Kind & Commands from & Waits \\
    \midrule
    Coding + person & SWE-bench Multilingual~\cite{swebench}, mini-SWE-agent & LLM waits as recorded, user waits between turns from Copilot agent sessions~\cite{agentic-wild,azure-ghcp} \\
    Auto coding     & Same trajectories, 1--6 tasks of one repository in a row & LLM waits as recorded \\
    RL rollout      & Same trajectories, 8 of one repository started together & LLM waits as recorded \\
    Terminal-Bench  & Terminal-Bench~\cite{terminalbench}, Terminus-2, tasks without network installs & LLM waits as recorded \\
    \bottomrule
  \end{tabular}
  \caption{Session kinds. Every session runs its recorded commands in the task's original image.}
  \label{tab:workloads}
\end{table}

\para{Servers} Two servers with Intel Xeon Gold 6548Y+ processors attach to one CXL device (\autoref{sec:impl}),
which gives each server 64\,GiB of CXL memory. Half of it belongs to the pool that the two servers share, so a
server can use the pool capacity that the other leaves unused. The other half cannot be shared, and only that
server can use it.
Each server emulates a slice of a dense cloud server. It runs Firecracker microVMs on 32 cores with 128\,GB of DRAM and
keeps snapshots on one NVMe SSD, which matches the 4\,GB of DRAM per core and the one SSD per 32 cores of
general-purpose cloud servers with local SSDs~\cite{ec2-general}. The device takes about 660\,ns per load, which
is slower than directly attached CXL memory and close to CXL memory behind a switch, 490--600\,ns~\cite{octopus}.

\para{Sessions} Every session replays its recorded commands in the task's original image (\autoref{tab:workloads}).
A driver starts each VM from a snapshot of a booted template, sends the commands in order, and waits the recorded
gap for each LLM reply. In the \emph{balanced} trace, sessions of each kind arrive at both servers as independent
Poisson processes for 60 minutes, 1{,}540 sessions in all. The \emph{weakly} and \emph{strongly imbalanced} traces
keep these sessions and arrival times and exchange autonomous coding sessions of server B with sessions with a
person of server A, 35\% and 50\% of the pairs. Both servers keep their session counts, and A receives more CPU
demand. Such imbalance is plausible in practice. A platform resumes a sandbox on the server that holds its
snapshot and tends to start one where its image is already cached, so sessions of one kind
gather on the same servers. It also places sandboxes by memory, so a difference in CPU demand between
servers goes unnoticed (\autoref{sec:mot-imbalance}).

\para{Conditions and metric} Three conditions use DRAM only. \emph{Reservation} starts a VM while its maximum
memory fits in the DRAM (1$\times$) or in twice the DRAM (2$\times$). Under memory pressure, \emph{snapshot} writes a snapshot of
the VM that has waited longest to the SSD.
\emph{Tiering only} is \sys without the shared pool and migration, and \sys adds both. \emph{Slowdown} is the
total time of the commands, including any delay before a command could start, divided by their total time with
DRAM only. It excludes the time a session waits to start, so we also report how many sessions start within
the 60 minutes.

\subsection{End-to-End Performance}
\label{sec:eval-main}

\begin{figure*}[t]
  \centering
  \includegraphics[width=\textwidth]{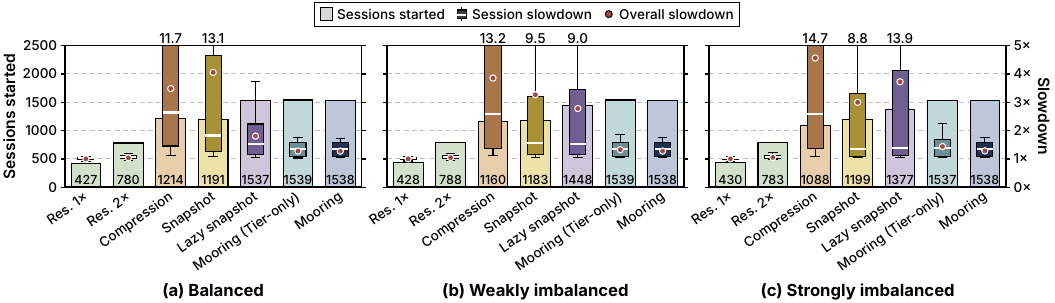}
  \caption{Sessions started and slowdown of commands on the three
    traces.}
  \label{fig:e1}
\end{figure*}

\sys started nearly every session and kept commands close to their DRAM-only time on all three traces
(\autoref{fig:e1}). On the balanced trace it started 1{,}538 sessions, and their commands took 1.27$\times$ their
DRAM-only time. Reservation started 427 and 780 sessions.

\para{Reservation} Reservation starts a VM only while its reserved memory fits, whether or not the memory is in
use. With reservations equal to the DRAM, the servers were fully reserved within 4 minutes and started only 427
sessions on the balanced trace. After the first 20 minutes, these VMs used 31--36\% of a server's DRAM and 4--5
of its 32 cores. With reservations of twice the DRAM, the servers started 780 sessions, which used 64--71\% of the DRAM and
9--11 cores, against 82--83\% and 33--36 cores with tiering only. Reservation thus leaves much of the memory and
most of the cores idle. Its commands ran fast, at 1.00$\times$ and 1.04$\times$, but the sessions that could not start paid for it. With the two reservations, 1{,}419 and 1{,}240 sessions
waited more than 60\,s to start, and none did with \sys.

\para{Snapshot} The snapshot baseline takes a snapshot only under DRAM pressure, of the VM that has waited
longest, as \sys does, so it is far stronger than a snapshot at every wait, which took 172$\times$. Commands
still took 3.00--4.05$\times$ their DRAM-only time on the three traces, with a P90 per-session slowdown of
8.83--13.10$\times$. Even the longest-waiting VM had waited only 13\,s at the median, so its next command
often arrived during the snapshot and waited for the write and the restore. The writes also queued on the SSD, where a snapshot
that first took 2.8\,s took 15\,s in the last 20 minutes.

\para{Lazy snapshot} Lazy snapshot removes the restore from the path of the next command, which helped on the
balanced trace: commands took 1.80$\times$, and the servers started 1{,}537 sessions. On the weakly and
strongly imbalanced traces, however, commands took 2.78$\times$ and 3.72$\times$, the latter above the
snapshot baseline. A lazily restored VM reads its pages from the SSD while its command runs, so the command is
only as fast as the SSD allows. On the strongly imbalanced trace, the SSD of server A was 98\% busy after the
first 20 minutes, and its commands took 5.76$\times$, against 1.15$\times$ on server B.

\para{Compression} Compression pays its cost in CPU time rather than on the SSD (\autoref{sec:mot-snapshot}).
Under the same pressure, the baseline compresses the memory of the VM that has waited longest, and a command
decompresses the pages that it touches. Commands took 3.48$\times$ on the balanced trace, and 3.85$\times$
and 4.56$\times$ on the imbalanced traces. The servers used 13\% more CPU time than with tiering only yet
completed 24\% fewer commands, and compression alone took about three cores per server. Compressed pages also
continue to occupy DRAM, so the memory pressure on the servers persisted.

\para{\sys} \sys frees the same memory, in the same order, without a snapshot, a restore, or compression. A
demotion does not stop the VM, and the next command reads the demoted pages in place, so it needs neither free
DRAM nor the SSD before it starts. With tiering only, commands stayed at 1.14--1.32$\times$ through the
hour. The servers took 28 snapshots, against 4{,}514, and their SSDs were busy only
3--4\% of the time, which left ample headroom.

\subsection{Imbalance Case Study}
\label{sec:eval-imbalance}

\begin{figure}[t]
  \centering
  \includegraphics[width=\columnwidth]{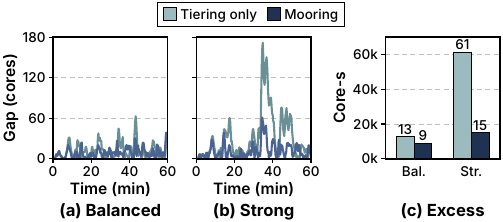}
  \caption{Gap between the two servers' CPU demand on (a) the balanced and (b) the strongly imbalanced trace.
    (c) Demand above one server's cores while the other had idle cores.}
  \label{fig:e4}
\end{figure}

Tiering frees memory, but it cannot help a server whose cores are overloaded, because a session stays on the
server where it started. A server's \emph{CPU demand} is the sum of its busy cores and the vCPUs that wait for a
core. When it exceeds the server's 32 cores, commands wait for a core even while the other server has idle
ones. \sys then migrates waiting VMs to that server. The benefit grows with the
imbalance. With tiering only, the slowdown rose from 1.28$\times$ on the balanced trace to 1.44$\times$ on the
strongly imbalanced one, whereas with \sys it stayed at 1.27--1.28$\times$ on all three traces
(\autoref{fig:e1}).

\autoref{fig:e4} shows the \emph{gap}, the difference between the two servers' CPU demands (a, b), and the
\emph{excess}, the demand above one server's 32 cores while the other's is at most 24 (c). Migration can remove
only the excess, because a VM moved to a server that is itself overloaded still waits for a core.

\para{Balanced trace} With equal arrival rates the servers still differ from moment to moment, but the gap is
small, 12 cores on average against 31 on the strongly imbalanced trace (\autoref{fig:e4}\textcolor{green!80!black}{a}), so migration has
little to gain. \sys migrated VMs 335 times and removed more than a quarter of the excess
(\autoref{fig:e4}\textcolor{green!80!black}{c}), and the slowdown was 1.27$\times$, against 1.28$\times$ with tiering only. Migration therefore incurs no penalty when the
servers are balanced.

\para{Strongly imbalanced trace} Here the imbalance itself causes the slowdown. Server A receives most of the
autonomous coding sessions, so it is overloaded while B has idle cores (\autoref{fig:e4}\textcolor{green!80!black}{b}). With tiering only,
commands took 1.60$\times$ on A but only 1.20$\times$ on B. \sys migrates waiting VMs to the server with idle
cores, which relieves A at a small cost to B. Commands took 1.33$\times$ on A and 1.24$\times$ on B, and the
slowdown over both servers fell from 1.44$\times$ to 1.28$\times$, nearly that of the balanced trace. About
three quarters of the excess disappeared (\autoref{fig:e4}\textcolor{green!80!black}{c}). The slowest sessions are those on A, so the tail
improved even more. The P90 of the per-session slowdown fell from 2.23$\times$ to 1.76$\times$.

\para{Shared pool} Memory is imbalanced as well. With tiering only, each server may use only its own share of
the CXL pool, so a server whose share is full must write snapshots of waiting VMs to the SSD even while the
other server's share has free capacity. \sys shares the pool, and free capacity moves to the server that lacks
it. With the pool shared and migration enabled, the servers wrote about a quarter to a third as many
snapshots, for example 18 instead of 59 on the strongly imbalanced trace.

\subsection{Tiering Ablation}
\label{sec:eval-tiering}

\begin{figure}[t]
  \centering
  \includegraphics[width=\columnwidth]{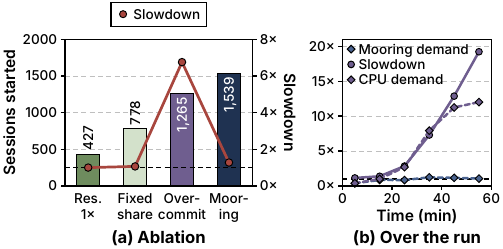}
  \caption{Tiering ablation on the balanced trace. (a) Number of sessions started and slowdown.
    (b) Slowdown and CPU demand with overcommit, and CPU demand with \sys.}
  \label{fig:e3}
\end{figure}

Adding CXL memory to a server is not enough. The servers start more sessions without slowing commands only when
the waiting VMs are demoted and their DRAM goes to the running commands. To show this, we start from reservation
with DRAM only, which started 427 sessions on the balanced trace, and add one mechanism at a time until we reach
\sys after three steps (\autoref{fig:e3}\textcolor{green!80!black}{a}). Throughout this ablation, \sys runs with the shared pool and migration
disabled, so the steps differ only in how they use the memory. The three conditions with CXL give a guest the
same DRAM and CXL nodes and use the same CXL capacity and copy engine.

\para{CXL as expansion} The first two steps add CXL memory, but neither frees the DRAM that waiting VMs hold. In
the first step, \emph{fixed share}, every VM reserves a DRAM share of half its memory when it starts and keeps
the rest in CXL, and Linux tiering in the guest decides what stays in DRAM~\cite{pond,tpp}. The servers started
778 sessions at 1.06$\times$, but about 39\,GiB of DRAM per server remained reserved and unused. The second step,
\emph{overcommit}, drops the reservation and starts a VM while the memory in use leaves room, as \sys does. It
started 1{,}265 sessions, but commands took 6.76$\times$ their DRAM-only time. The waiting VMs kept the DRAM, so
the running commands took their new pages from CXL. After the first 20 minutes, 36--40\% of a running VM's memory
was in CXL, against 12--16\% with \sys. Memory in CXL is slower to access, so each command used more CPU time and ran longer. More commands then ran at
the same time, and their CPU demand exceeded the server's cores. A command that waits for a core takes still
longer and overlaps with more commands, which amplifies the overload. By the end of the run, the commands
demanded 12 times the cores that a server has (\autoref{fig:e3}\textcolor{green!80!black}{b}).

\para{Demotion in waits} The third step, \sys, adds the demotion of waiting VMs, the longest wait first. Their
pages go to CXL, and the DRAM that they release serves the running commands. After the first 10 minutes, the CPU demand stayed at
27--39 cores, close to a server's 32, and the servers started 1{,}539 sessions at 1.28$\times$. They ran more VMs than the overcommit condition on the
same cores, so the number of VMs does not explain the overload. Demoting the waiting VMs removed it.

\subsection{Migration Cost}
\label{sec:eval-migration}

\begin{figure}[t]
  \centering
  \includegraphics[width=\columnwidth]{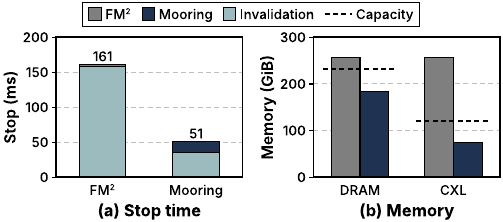}
  \caption{Cost of a migration: (a) VM migration stop time (b) Required memory for VMs}
  \label{fig:e7}
\end{figure}

We compare \sys with FM$^2$~\cite{fm2}, which runs a VM from DRAM and keeps a replica of its memory in a CXL
pool, by emulating it in our prototype and migrating 28 waiting VMs one at a time with each method. \sys
shrinks the cache maintenance of a migration (\autoref{fig:e7}\textcolor{green!80!black}{a}). Its write logs record the pages that the VM has
written, so the destination invalidates only these pages, 339\,MiB at the median (\autoref{sec:design-pool}).
FM$^2$ has no such logs, and a destination cannot tell which lines of the VM it still caches, so it must
invalidate the VM's whole memory, 1.5\,GiB. With this invalidation counted in the stop, \sys stops a VM for
51\,ms and FM$^2$ for 161\,ms. The rest of the stop is longer in \sys, 16\,ms against 3\,ms,
because the source prepares the VM's EPT for the destination during the stop. The destination reuses the
entries of the pooled pages, but the entries of the pages that the VM still held in DRAM point to the source's
memory, so the source removes them and the destination builds them again.

The replica costs memory (\autoref{fig:e7}\textcolor{green!80!black}{b}). FM$^2$ keeps replicas only for the VMs that an operator expects to
migrate, but \sys chooses a VM only when its next command arrives, from
the servers' load at that moment. To migrate VMs in this way, FM$^2$ would need a
replica of every VM. We calculate the
memory this takes from the usage measured on the balanced trace, where the VMs that \sys hosted held 183\,GiB of
DRAM and 74\,GiB of CXL memory on average. Because FM$^2$ runs VMs from DRAM, it would need all 257\,GiB in DRAM,
more than the 232\,GiB that the two servers give VMs. It would need the same again in CXL for the replicas, about
twice the 128\,GiB of CXL memory that the two servers have. Keeping the replicas current also wrote 2.9\,GiB to CXL per migration at the median.

\subsection{Use Case: Scale-Out}
\label{sec:eval-fleet}

\begin{figure}[t]
  \centering
  \includegraphics[width=\columnwidth]{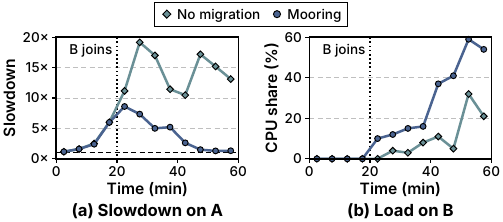}
  \caption{Scale-out: server B joins the overloaded server A after 20 minutes. (a) Slowdown of the commands on A.
    (b) Share of the CPU demand on B.}
  \label{fig:e6}
\end{figure}

In this use case, server A alone serves the sessions of two servers, twice its share, until an operator adds server
B after 20 minutes to relieve it (\autoref{fig:e6}). In this experiment only, \sys promotes pool pages to a server's
free DRAM before it saves a VM to the SSD. B helps only as fast as load reaches it. Without migration, B receives
only new sessions, so A stayed overloaded. The slowdown of its commands was still 13.1$\times$ in the last five
minutes, and B never carried more than 32\% of the CPU demand. \sys migrated waiting VMs 194 times, 168 of them
from A to B and about half of them in the first five minutes after B joined. After that, \sys migrated fewer VMs,
because B had fewer idle cores and less free DRAM left for them. A's slowdown returned to 1.3$\times$ in the last
ten minutes, close to the 1.27$\times$ that \sys reaches when both servers run from the beginning, and B carried
more than half of the CPU demand. Over the hour, \sys started 1,538 sessions with a slowdown of 2.61$\times$,
against 1,273 sessions and 5.98$\times$ without migration.
\section{Related Work}
\label{sec:discussion}

\para{VM migration.} Live migration copies a VM's memory to another server~\cite{live-migration}, as Sandpiper
does to relieve hotspots~\cite{sandpiper}, and Grapentin et al.\ resume a VM from disaggregated memory without
pre-copy~\cite{grapentin}. FM$^2$ hands a DRAM-resident VM over through a shadow copy in a CXL pool, in which each
region belongs to one host at a time, and then copies the VM into the destination's DRAM~\cite{fm2}. Snapshot
restores also take translation faults even after the guest's pages arrive~\cite{reap,faasnap}. PAVE prebuilds EPT
entries for nested microVM restore~\cite{pave}, and CXLfork copies or attaches snapshot tables for a new VM and
gives writers private copies~\cite{cxlfork}. In \sys the pool is the VM's home: memory is held once, only CPU state
moves, and the destination continues the same VM with its live, writable EPT.

\para{Coherence across hosts.} Tigon and CXLalloc coordinate updates to structured data~\cite{tigon,cxlalloc}, and
HydraRPC passes messages through CXL memory while bypassing the CPU caches~\cite{hydrarpc}. These systems decide
which data the hosts share and how they access it.
\sys runs each VM on one host at a time, so the source writes back the pages recorded in the hypervisor's write logs
and the destination invalidates its cached copies of them.

\para{Tiering for VMs.} vTMM tiers guest memory from the host through the EPT~\cite{vtmm}. HeteroOS and Demeter
let the guest place pages while the host sizes each tier~\cite{heteroos,demeter}, and Pond fixes a VM's pool share
at creation~\cite{pond}. \sys demotes pages only while a sandbox waits, gives the freed DRAM to the sandboxes that execute commands, and
keeps the CXL node at fixed pool addresses.

\para{Freeing sandbox memory.} Agent platforms snapshot idle sandboxes~\cite{e2b,agent-substrate,dsec}, and serverless and datacenter systems
offload or compress idle memory~\cite{faasmem,tmo}. REAP and FaaSnap shorten a restore by prefetching the pages
an earlier run touched~\cite{reap,faasnap}, and Medes deduplicates the memory of idle
sandboxes~\cite{medes}. Each brings the memory back before or during the next command. \sys reads idle pages in place and snapshots a VM only when the pool is under pressure.

\section{Conclusion}
\label{sec:conclusion}

\sys treats the waits of agent sandboxes as the time to move their memory and the sandboxes themselves. A
waiting sandbox releases its DRAM to the sandboxes that execute commands, and its pages remain accessible in a
CXL pool that all servers share, so its next command needs no restore and can run on a server with idle cores.
In our evaluation on a two-server testbed with a shared CXL memory device, \sys hosted 3.6$\times$ as many sandboxes as memory
reservation. With lightweight migration, commands took 1.27--1.28$\times$ their DRAM-only time on balanced and
imbalanced traces alike, compared with 3.00--4.05$\times$ with snapshots taken under the same memory pressure. The waits that make the memory of an agent sandbox costly to hold are
thus also the points at which it can be reclaimed and relocated at low cost.

\bibliographystyle{IEEEtran}
\bibliography{refs}

\end{document}